\documentclass[letterpaper]{article}
\usepackage{aaai2027}
\usepackage[hyphens]{url}
\usepackage{graphicx}
\usepackage{amsmath}
\usepackage{colortbl}
\usepackage{booktabs}
\usepackage{algorithm}
\usepackage{algorithmic}
\newcommand{\gain}[1]{\(\uparrow\)\textcolor{green!45!black}{#1}}
\newcommand{\loss}[1]{\(\downarrow\)\textcolor{red!65!black}{#1}}
\newcommand{\harmreduction}[1]{\(\downarrow\)\textcolor{green!45!black}{#1}}

\usepackage{natbib}
\usepackage{caption}
\title{Lost in the Expansion: Anchor-Guided Tuning for Expansion-Robust\\LLM Reranking}
\author{
    Jiacheng Zhu\textsuperscript{\rm 1},
    Bing Li\textsuperscript{\rm 1}\corresponding,
    Chenfeifei Zhu\textsuperscript{\rm 2},
    Junda Lu\textsuperscript{\rm 3},
    Wei Cui\textsuperscript{\rm 4},
    Jiawei Du\textsuperscript{\rm 4}
}
\affiliations{
    \textsuperscript{\rm 1}School of Information and Communication Engineering, University of Electronic Science and Technology of China, China\\
    \textsuperscript{\rm 2}Faculty of Liberal Arts and Social Sciences, The Education University of Hong Kong, China\\
    \textsuperscript{\rm 3}Western Sydney University, Australia\\
    \textsuperscript{\rm 4}Institute of Advanced Intelligence and Computing, Agency for Science, Technology and Research (A*STAR), Singapore\\
    jasonzhu@std.uestc.edu.cn, bing\_li@uestc.edu.cn, s1169346@s.eduhk.hk,\\
    Junda.Lu@westernsydney.edu.au, cui\_wei@i2r.a-star.edu.sg, dujw@a-star.edu.sg
}

\begin{document}

\maketitle

\begin{abstract}
Candidate expansion is widely assumed to improve generative listwise reranking by 
exposing more evidence. However, deeper candidate pools are not always beneficial 
since they may lose evidence already discovered from a shallow pool, a phenomenon we 
term \emph{lost in the expansion}. We study this effect via a gain-harm 
decomposition of candidate expansion, in which gain denotes newly found evidence 
and harm denotes loss of existing evidence. Based on this, we propose AGLET, a 
plug-and-play tuning objective for generative listwise rerankers. AGLET is trained 
against a frozen shallow-pool anchor. It rewards improvements on expanded lists while 
penalizing evidence displacement, yet its inference-time input and output formats remain 
unchanged. Across diverse generative listwise rerankers spanning 4B and 7B models, 
AGLET delivers consistent ranking improvements across all evaluated models, with its 
advantage persisting stably even on deeper candidate pools. The analysis further 
shows that AGLET improves evidence retention while reducing harm, thereby enhancing both 
ranking quality and robustness against evidence displacement. 
Code is available at \url{https://github.com/BdLI-group/AGLET}.
\end{abstract}

\section{Introduction}

Generative listwise rerankers, which jointly order a candidate set rather than scoring documents independently, have become prominent second-stage rankers in modern retrieval pipelines. Implementations
span proprietary LLMs \citep{sun2023rankgpt}, fine-tuned open-source models
\citep{pradeep2023rankvicuna,pradeep2023rankzephyr}, specialized
encoder-decoder architectures \citep{yoon2024listt5}, and distilled rerankers
\citep{tamber2025lit5}. 

Despite its effectiveness, second-stage rerankers face an underlying limitation: they can \emph{only} exploit candidates generated by the first-stage retriever. This shallow cutoff imposes a \emph{hard recall ceiling}: relevant items excluded before reranking cannot appear in the output, regardless of the reranker's capability. This limitation is particularly critical in tasks such as multi-hop QA \citep{yang2018hotpotqa} and long-context conversational retrieval~\citep{maharana2024locomo, wu2024longmemeval}, where relevant information may span multiple
documents. A shallow pool can omit intermediate facts from
different documents needed for multi-hop reasoning, or an earlier statement
or later update needed for conversational queries. If such information falls
outside the pool, the reranker cannot recover that evidence. Increasing
the candidate depth seems to create an opportunity to overcome this ceiling. A desirable property of a reranker is therefore \emph{expansion robustness}: a reranker should exploit new candidates without sacrificing evidence recovered at a shallower depth.

\begin{figure}[t]
    \centering
    \includegraphics[width=\columnwidth]{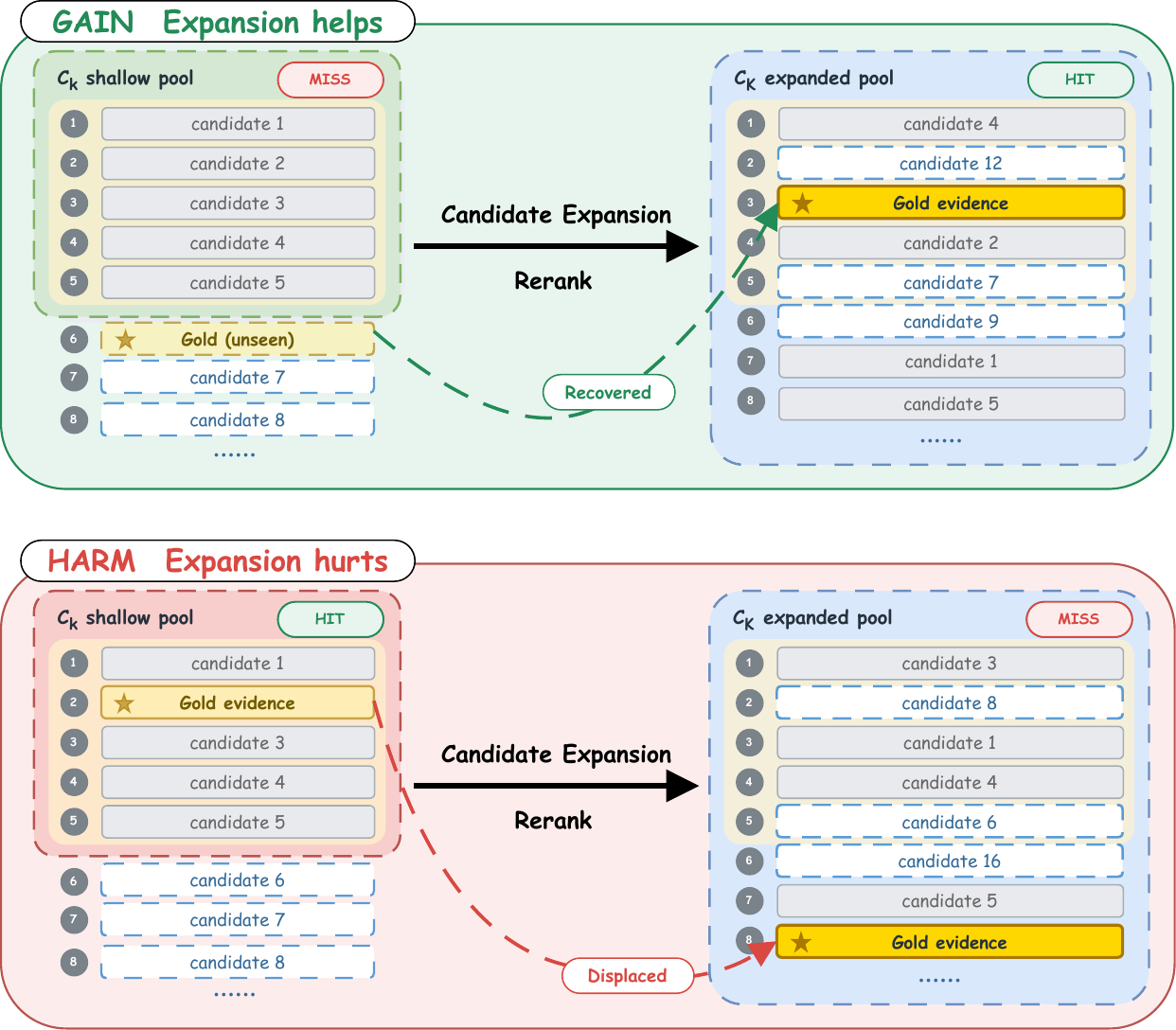}
\caption{\emph{Lost in the expansion}: deeper pools may recover missed
evidence (\emph{Gain}, top) but also displace previously recovered evidence
(\emph{Harm}, bottom).}
    \label{fig:gain-harm-overview}
\end{figure}

In practice, expansion can backfire: expanding the candidate pool can degrade, rather than improve, ranking quality. New candidates provide recovery opportunities but also reshape the joint context. Because LLM-based rerankers are known to be sensitive to candidate order and position~\citep{tang2024foundinthemiddle,wang2024fair}, the added candidates may displace evidence that was correctly ranked in the shallow pool. We term this failure \emph{lost in the expansion}.

A closer examination reveals two opposing query-level behaviors, illustrated in Fig.~\ref{fig:gain-harm-overview}: \emph{Gain}, where expansion recovers evidence missed at the shallow pool, and \emph{Harm}, where it displaces evidence recovered at the shallow pool. Gain captures exploitation of new evidence opportunities, whereas Harm captures
failure to preserve existing evidence. Thus, ranking metrics (e.g., nDCG) alone do not fully characterize expansion robustness, as improvements on some queries can conceal evidence displacement on others. Expansion robustness therefore requires both increasing evidence recovery and minimizing evidence displacement.

\begin{table}[ht]
\centering
{\small
\begin{tabular*}{\columnwidth}{@{\extracolsep{\fill}}lcccc@{}}
\toprule
\(\boldsymbol{C}_{\boldsymbol{k}}\)& \textbf{Gain} & \textbf{Harm} & \textbf{Net} & \textbf{$\Delta$nDCG@5} \\
\midrule
$C_{20}$  & $7.78_{0.13}$ & $7.38_{0.17}$ & $+0.41_{0.05}$ & $+0.73_{1.88}$ \\
$C_{50}$ & $7.93_{0.21}$ & $9.91_{0.03}$ & $-1.98_{0.18}$ & $-1.01_{3.65}$ \\
\bottomrule
\end{tabular*}}
\caption{Gain and Harm (\%), Net (pp), and nDCG@5 change (points) from \(C_5\) to \(C_{20}\) or \(C_{50}\) across seven rerankers and three benchmarks.}
\label{tab:pilot-gain-harm}
\end{table}

The Gain–Harm decomposition in Table~\ref{tab:pilot-gain-harm} makes this
trade-off explicit. From $C_5$ to
$C_{20}$, Gain and Harm nearly offset (7.78\% vs.\ 7.38\%); at $C_{50}$,
Gain changes little while Harm rises to 9.91\%, so Net turns negative:
displacement outgrows recovery. Unlike ranked-list truncation
\citep{meng2024rankedlisttruncation}, we study how the same reranker behaves
as candidates expand. How can generative listwise rerankers be made
\emph{expansion-robust}?

To address this question, we propose \emph{AGLET}, an \textbf{A}nchor-\textbf{G}uided \textbf{L}istwise \textbf{E}xpansion \textbf{T}uning model for robust generative reranking. Before training,
AGLET uses the frozen backbone to produce a shallow-pool ranking for each
query, which serves as an anchor for optimizing rollouts on an expanded
candidate pool. Its reward encourages improvements over the anchor and the
recovery of newly exposed evidence, while penalizing evidence displacement
and rank degradation of previously recovered items. As a drop-in tuning objective, AGLET requires no architectural or inference-time modifications. At inference, the reranker retains its standard
interface and requires neither the anchor nor gold labels.

Extended experiments across seven 4B and 7B generative listwise rerankers show that AGLET improves
macro-average nDCG@5 for every backbone at both $C_{20}$ and $C_{50}$. It raises Net from 0.41 to 3.93 points at $C_{20}$ and from $-1.98$ to 3.59 points at $C_{50}$ by increasing evidence recovery while reducing evidence
displacement. AGLET uses \(C_{20}\) as its only expanded training depth. At \(C_{50}\), every backbone gains more over its corresponding untuned model than at \(C_{20}\). This shows that the reranking improvements transfer to an unseen candidate depth under the evaluated protocols.

\section{Related Work}

\noindent\textbf{Neural and LLM Reranking.} Modern retrieval pipelines combine
dense or late-interaction retrievers with stronger second-stage
rerankers~\citep{karpukhin2020dpr,khattab2020colbert,chen2024m3embedding,zhou2025llm4reranking};
neural rerankers apply stronger models to shorter candidate lists.
Sequence-to-sequence rerankers such as monoT5 reformulate ranking as text
generation \citep{nogueira2020monot5}, and supervised listwise variants rank a
candidate list jointly \citep{zhuang2023rankt5,yoon2024listt5,tamber2025lit5}. LLM-based rerankers prompt or fine-tune a generative model to compare
candidates and emit an ordering \citep{sun2023rankgpt,pradeep2023rankvicuna,
pradeep2023rankzephyr}, with recent work exploring pairwise prompting
\citep{qin2024pairwise} and setwise ranking \citep{zhuang2024setwise}.
Yet rerankers are optimized at a fixed candidate depth and degrade as the
pool expands. AGLET optimizes expanded rankings against a frozen shallow-pool
anchor, rewarding new evidence recovery while penalizing lost or demoted
previously recovered evidence, without altering the standard generative
listwise interface.

\noindent\textbf{Candidate Expansion and Ranking Robustness.}
Prior work studies reranking robustness from several complementary perspectives. Long-context analyses show that LLM performance depends strongly on input length and evidence position, often exhibiting a U-shaped positional curve \citep{liu2024lostinthemiddle}, and that nominally large context windows do not ensure robust performance on complex tasks \citep{hsieh2024ruler}. Listwise ranking studies expose sensitivity to candidate order and position: permutation self-consistency can improve ranking quality \citep{tang2024foundinthemiddle}, whereas systematic positional biases can distort model judgments \citep{wang2024fair}. Self-calibrated reranking targets prediction reliability \citep{ren2025selfcalibrated}, while ranked-list truncation selects how many candidates should be passed to the reranker \citep{meng2024rankedlisttruncation}. Collectively, these works address within-list position and order, confidence calibration, or candidate-depth selection, but not whether evidence recovered from a shallow pool is retained after that pool expands.

\noindent\textbf{Reward-Based Tuning.}
Language-model behavior can be shaped by objectives beyond next-token
likelihood, from reward-model-based training \citep{ouyang2022training} to
direct preference objectives \citep{rafailov2023direct,meng2024simpo,
hong2024orpo,ethayarajh2024kto}.
Parameter-efficient adaptation such as LoRA \citep{hu2021lora} and group-relative
policy optimization (GRPO) \citep{shao2024deepseekmath,guo2025deepseekr1} make
this style of tuning practical for large backbones. Concurrent work applies
GRPO to LLM reranking: REARank uses RL to improve reasoning during listwise
reranking \citep{zhang2025rearank}, and Rank-R1 enhances reasoning in setwise
rerankers via the same substrate \citep{zhuang2025rankr1}. 
Unlike methods that explicitly reward reasoning quality, AGLET scores expanded rankings against a frozen shallow-pool anchor to optimize evidence retention and recovery across candidate depths. 


\begin{figure*}[t]
    \centering
    \includegraphics[width=0.95\textwidth]{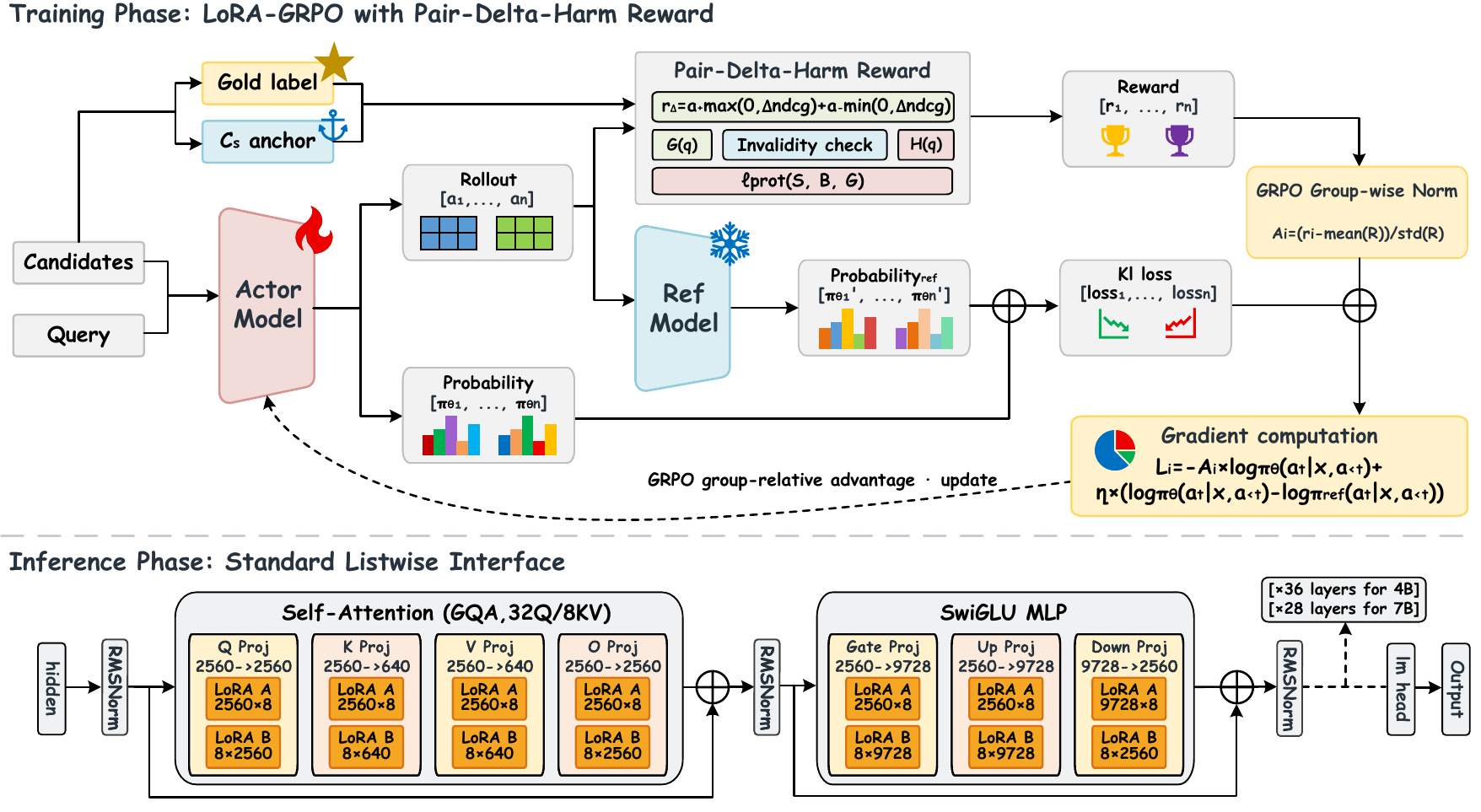}
    \caption{AGLET framework: training and inference pipeline.}
    \label{fig:aglet-architecture}
\end{figure*}

\section{Candidate Expansion Decomposition}

\subsection{Task Setting}
For a query \(q\), let \(C_s(q)\) denote a shallow candidate pool and
\(C_K(q)\) an expanded pool produced by the same first-stage retriever,
where \(C_s(q)\subset C_K(q)\) and \(s<K\). Let \(R_\theta(q,C)\) be the ordered list produced by a
generative listwise reranker with parameters \(\theta\), and let \(G(q)\)
denote the gold evidence set. The reranking output at candidate depth
\(d\) is $S_d(q)=R_\theta(q,C_d(q))$, $d\in\{s,K\}$. To isolate the effect of candidate expansion, we evaluate both outputs at the same top-\(s\) cutoff. Specifically, let
{\small
\begin{equation}
N_d(q)
=
\frac{
\sum_{i=1}^{s}
\mathbf{1}[S_d(q)_i\in G(q)]/\log_2(i+1)
}{
\sum_{i=1}^{\min(|G(q)|,s)}
1/\log_2(i+1)
},
\quad d\in\{s,K\},
\label{eq:ndcg}
\end{equation}}
Here \(N_d(q)\) is nDCG@\(s\) for \(C_d(q)\). We use the same cutoff
at both depths and evaluate queries with \(G(q)\ne\emptyset\). Unless otherwise stated, we set \(s=5\) and evaluate
\(K\in\{20,50\}\) as default setting\footnote{We choose
\(s=5\) to align the shallow-pool with the top-5 evaluation cutoff, while AGLET is not tied to a fixed shallow depth.}, while training AGLET only at \(K=20\).

\noindent\textbf{\emph{Lost-in-the-expansion}}. Although \(C_K(q)\) exposes the reranker to more potentially relevant
evidence, it does not guarantee \(N_K(q)\geq N_s(q)\). Empirically, we
observe that nDCG@\(s\) often \emph{decrease} as the input pool expands from
\(C_s\) to \(C_K\), indicating that newly introduced candidates may
displace evidence previously ranked in the top \(s\). We refer to this
cross-depth degradation as \emph{lost in the expansion}. The average change induced by
expansion is
\begin{equation}
\Delta_{s\rightarrow K}
=
\frac{1}{|\mathcal{Q}|}
\sum_{q\in\mathcal{Q}}
\left(N_K(q)-N_s(q)\right),
\end{equation}
where a negative value indicates aggregate degradation after expansion.


\subsection{Gain-Harm Expansion States}
In fact, the aggregate change \(\Delta_{s\rightarrow K}\) does not reveal how
expansion affects individual queries: newly recovered evidence on some
queries may offset the displacement of previously recovered evidence on
others. We
therefore dive into the behaviors behind expansion and decompose it into four mutually
exclusive query-level states: \emph{Gain}, \emph{Harm}, \emph{Preserved},
and \emph{Failed}: 
\begin{equation}
\begin{aligned}
\mathrm{Gain}_K(q)&=\mathbf{1}\!\left[y_s(q)=0 \wedge y_K(q)=1\right],\\
\mathrm{Harm}_K(q)&=\mathbf{1}\!\left[y_s(q)=1 \wedge y_K(q)=0\right],\\
\mathrm{Preserved}_K(q)&=\mathbf{1}\!\left[y_s(q)=1 \wedge y_K(q)=1\right],\\
\mathrm{Failed}_K(q)&=\mathbf{1}\!\left[y_s(q)=0 \wedge y_K(q)=0\right],
\end{aligned}
\label{eq:gain-harm}
\end{equation}
Here \(y_d(q)=\mathbf{1}[S_d(q)_{1:s}\cap G(q)\ne\emptyset]\) is the top-\(s\) hit indicator. Gain and Harm capture newly recovered and displaced evidence, respectively,
while Preserved and Failed denote stable success and persistent failure. The four states use
valid output pairs. Full nDCG@5 treats invalid outputs as empty rankings.

For the set of valid paired queries \(\mathcal{Q}_K\), the net effect of
expansion is
\begin{equation}
\mathrm{Net}_K=
\frac{1}{|\mathcal{Q}_K|}
\sum_{q\in\mathcal{Q}_K}
\left(\mathrm{Gain}_K(q)-\mathrm{Harm}_K(q)\right),
\end{equation}
which equals the change in Any@\(s\) from \(C_s\) to \(C_K\) on the same
valid query pairs. Positive values indicate that Gain exceeds Harm, and
negative values indicate the reverse. Since it captures only binary recovery, we complement it with
nDCG@\(s\) for rank-sensitive, multi-evidence changes and a protected-evidence
term that penalizes the loss or demotion of evidence recovered at the shallow
depth.

Aggregate nDCG@\(s\) can hide Harm when gains on some queries offset
losses on others. Low Harm can also reflect a reranker that rarely uses new
candidates. AGLET therefore optimizes recovery and retention relative to
a shallow-pool anchor.

\section{AGLET}

\subsection{Overview}
The core idea of AGLET is to use the frozen shallow-pool ranking as a query-specific behavioral anchor for expanded-pool optimization, instead of optimizing the ranking quality alone at $C_K$. AGLET evaluates each
expanded ranking relative to the behavior established at \(C_s\), encouraging
the model to exploit additional candidates while constraining the loss of evidence already recovered by the shallow-ranker. 

As illustrated in Fig.~\ref{fig:aglet-architecture} and Algorithm~\ref{alg:aglet}, the training process of AGLET is four-fold: First, the frozen pretrained reranker
processes \(C_s(q)\), and its output is cached as the shallow-pool anchor. Second, the trainable policy receives \(C_K(q)\) and samples multiple expanded
rankings. Third, each rollout is compared with the anchor using the gold
evidence to determine whether it improves overall ranking quality, changes
retrieval from a miss to a hit or from a hit to a miss, and demotes any
anchor-recovered gold item. These signals are combined into an anchor-relative
reward that balances evidence recovery against evidence preservation. Finally,
GRPO normalizes the rewards within each rollout group and updates the policy
through LoRA, with KL regularization toward the frozen pretrained reference
policy.

At inference, the tuned model directly reranks \(C_K(q)\) using the original
listwise prompt and output format. The anchor, gold evidence, reward
computation, and reference policy are used only during training, introducing
no additional inference-time modules or changes to the reranking interface.

\begin{algorithm}[tb]
\caption{AGLET Training}
\label{alg:aglet}
\footnotesize
\textbf{Input}: Frozen backbone \(\theta_0\), train queries \(\mathcal{Q}\),
pools \(C_5(\cdot),C_{20}(\cdot)\), gold evidence \(G(\cdot)\),
group size \(k\)\\
\textbf{Output}: LoRA-adapted parameters \(\Delta\theta\)
\begin{algorithmic}[1]
\STATE \textbf{// Phase 1: Cache shallow-pool anchor (frozen model, no gradient)}
\FOR{each \(q\in\mathcal{Q}\)}
    \STATE \(B(q) \leftarrow R_{\theta_0}(q,\,C_5(q))\)
\ENDFOR
\STATE \textbf{// Phase 2: GRPO with anchor-relative reward}
\FOR{each training step}
    \STATE Sample minibatch \(\mathcal{B}\subset\mathcal{Q}\)
    \FOR{each \(q\in\mathcal{B}\)}
        \STATE Sample \(k\) rollouts \(S^{(1:k)} \leftarrow R_\theta(q,\,C_{20}(q))\)
        \FOR{\(j=1\) to \(k\)}
            \STATE \(R_{q,j} \leftarrow \mathcal{R}_{\mathrm{aglet}}(S^{(j)};\,B(q),\,G(q))\)
        \ENDFOR
        \STATE \(A_{q,j} \leftarrow (R_{q,j} - \bar{R}_q)\,/\,(\hat{\sigma}_q+\varepsilon)\)
        \COMMENT{group mean/std, \(\varepsilon=10^{-6}\)}
    \ENDFOR
    \STATE Update \(\theta\) with clipped GRPO using old-policy token ratios
    and low-variance token-level KL to the frozen reference policy
    \(\pi_{\theta_0}\).
\ENDFOR
\STATE \textbf{return} \(\Delta\theta\)
\end{algorithmic}
\end{algorithm}

\subsection{Shallow-Pool Behavioral Anchor}

For each query \(q\), we apply the frozen pretrained reranker
\(\theta_0\) to the shallow candidate pool \(C_s(q)\) and cache its output:
\begin{equation}
B(q)=R_{\theta_0}(q,C_s(q)).
\end{equation}
The resulting ranking provides a fixed, query-specific reference for the
model's original shallow-pool behavior. During
training, the policy \(\theta\), initialized from \(\theta_0\), receives only
the expanded pool \(C_K(q)\), \(B(q)\) is excluded from the prompt and used
solely to compute the anchor-relative reward. The policy must therefore learn expansion-robust behavior through parameter updates rather than copying the shallow ranking.

This output-level anchor is distinct from the frozen reference policy used for
KL regularization: \(B(q)\) defines the cross-depth ranking comparison,
whereas the reference policy constrains distributional drift during
optimization.

\subsection{Pair-Delta-Harm Objective}
For each expanded rollout \(S=R_\theta(q,C_K(q))\), AGLET evaluates its
behavior relative to the shallow anchor \(B(q)\) using the gold evidence
\(G(q)\), rather than solely rewarding expanded-list quality. The
objective captures three complementary aspects of the cross-depth transition:
overall ranking change, query-level Gain and Harm, and item-level preservation
of anchor-recovered evidence.

\subsubsection{Anchor-relative component.} We first measure the change in nDCG@\(s\) relative to the anchor:
{\small
$$\Delta_{\mathrm{nDCG}}(q)
=
\mathrm{nDCG}@s(S,G(q))
-
\mathrm{nDCG}@s(B(q),G(q)).$$}
The corresponding reward is
{\small
\begin{equation}
r_\Delta(q)
=
\alpha_+
[\Delta_{\mathrm{nDCG}}(q)]_+
-
\alpha_-
[-\Delta_{\mathrm{nDCG}}(q)]_+,
\end{equation}}
where \([z]_+=\max(0,z)\) and \(\alpha_+>\alpha_->0\). This term provides
fine-grained, rank-sensitive feedback on improvement or degradation relative
to the shallow-pool behavior. The asymmetric weights favor beneficial
exploration of the expanded pool over conservative replication of the anchor.

\subsubsection{Gain-Harm reward.}
We directly reuse the expansion states defined in
Eq.~\eqref{eq:gain-harm}. For reward computation, the shallow state is
instantiated by the frozen anchor, $y_s(q)=
\mathbf{1}\!\left[B(q)_{1:s}\cap G(q)\neq\emptyset\right]$, and the expanded state by the sampled rollout $y_K(q)=
\mathbf{1}\!\left[S_{1:s}\cap G(q)\neq\emptyset\right]$. 
Thus, $g(q)=\mathrm{Gain}_K(q)$ rewards an anchor miss that becomes an expanded
hit, whereas \(h(q)=\mathrm{Harm}_K(q)\) penalizes the reverse. The
Gain--Harm reward is \(r_{gh}(q)=\beta g(q)-\lambda h(q)\). This aligns the
training objective with the query-level expansion diagnostics used in
evaluation.

\subsubsection{Protected evidence.}
Gain and Harm do not capture partial displacement: an expanded ranking may
retain at least one gold item while losing others. We therefore protect the gold items recovered by the anchor:
{\small
\begin{equation}
P(q)=G(q)\cap B(q)_{1:s}.
\end{equation}}
Let the truncated discounted value of item \(x\) in ranking \(X\) be
{\small
\begin{equation}
D_X(x)=
\begin{cases}
\dfrac{1}{\log_2(\mathrm{pos}_X(x)+1)},
& x\in X_{1:s},\\[6pt]
0, & \text{otherwise}.
\end{cases}
\end{equation}}
The protected-evidence loss is
{\small
\begin{equation}
\ell_{\mathrm{prot}}(S,B,G)
=
\frac{
\sum_{x\in P(q)}
\left[D_{B(q)}(x)-D_S(x)\right]_+
}{
\sum_{x\in P(q)}D_{B(q)}(x)+\epsilon
}.
\end{equation}}
This term penalizes the loss of protected items: preserving an item incurs no penalty, while removing it from the top \(s\) incurs its full anchor discount. For example, with \(s=5\), moving a gold item from rank~1 to rank~5 contributes \(1-1/\log_2(6)\approx0.61\) to the numerator, whereas moving it outside the top five contributes its full anchor discount (1.0 for an item originally ranked first).

\subsubsection{Full objective.} The full expanded-depth reward combines these components:
{\small
\begin{equation}
\mathcal{R}_{\mathrm{aglet}}
=
\begin{cases}
-\rho, & S \text{ is invalid},\\
r_\Delta(q)
+r_{gh}(q)
-\mu\ell_{\mathrm{prot}}(S,B,G),
& \text{otherwise}.
\end{cases}
\end{equation}}
where \(\beta,\lambda,\mu,\rho>0\). Invalid S include formatting
failures, duplicate or out-of-range indices, and missing ranking entries, will receive a fixed reward.

The components operate at complementary granularities:
\(r_\Delta(q)\) measures overall rank-sensitive change, \(g(q)\) and \(h(q)\)
capture miss-to-hit and hit-to-miss transitions, and
\(\ell_{\mathrm{prot}}\) detects item-level displacement that remains hidden
when Any@\(s\) is unchanged. 


\subsection{Optimization and Inference}
We optimize the expanded-pool policy with GRPO \citep{shao2024deepseekmath}. For each training query, the policy samples multiple rankings over \(C_K(q)\), each scored by \(\mathcal{R}_{\mathrm{aglet}}\). GRPO converts the group-normalized rewards into relative advantages and updates the policy through Low-Rank Adaptation (LoRA) \citep{hu2021lora}, with KL regularization (coefficient \(\eta\)) toward the frozen pretrained
reference policy. The shallow anchor defines the cross-depth reward, whereas the reference policy constrains distributional drift during optimization.

At inference, the tuned model receives the same query candidate list input
and emits the same ranking format as the base reranker. The shallow anchor,
gold evidence, reward computation, and reference policy are no longer
required. AGLET therefore changes the training objective while preserving the
standard generative listwise inference interface.

\section{Experiments}

\subsection{Experimental Setup}

\subsubsection{Benchmarks.} We evaluate on four retrieval benchmarks spanning multi-hop reasoning,
long-memory QA, and multi-turn conversational retrieval: \textit{i})~LoCoMo \citep{maharana2024locomo} is a benchmark for evaluating
very long-term conversational memory, featuring 10 multimodal dialogues
averaging 300 turns across up to 35 sessions, with QA pairs that assess
factual understanding and temporal reasoning across sessions.
\textit{ii})~HotpotQA \citep{yang2018hotpotqa} is a benchmark requiring
multi-hop reasoning across multiple Wikipedia documents to answer complex
natural language questions.
\textit{iii})~ImplexConv \citep{li2025implexconv} is a multi-turn
conversational retrieval benchmark where each example spans roughly 100
conversation sessions and requires implicit reasoning: relevant information
is embedded in subtle, semantically distant connections rather than explicit
statements.
\textit{iv})~LongMemEval-S \citep{wu2024longmemeval} is a comprehensive
benchmark designed to evaluate five core long-term memory capabilities
(information extraction, multi-session reasoning, knowledge updates, temporal
reasoning, and abstention) in continuous chatbot interactions, with the S
variant containing roughly 115K tokens and 40 sessions per example.

In our experiments, we randomly sample 380, 400, and 400 questions from the
test sets of LoCoMo, HotpotQA, and ImplexConv respectively for evaluation. 
For LongMemEval-S, we randomly sample 150 questions for zero-shot evaluation.
Because longer candidate lists can exceed the 7B models' 128K context window,
we evaluate those models up to \(C_{10}\) and the 4B models up to \(C_{50}\).
Table~\ref{tab:data-splits} summarizes the resulting data splits.

\begin{table}[htb]
\centering
\footnotesize
\begin{tabular*}{\columnwidth}{@{\extracolsep{\fill}}lrrrr@{}}
\toprule
\textbf{Dataset} & \textbf{Train} & \textbf{Validation} & \textbf{Test} & \textbf{Total} \\
\midrule
LoCoMo & 1,278 & 229 & 380 & 1,887 \\
HotpotQA & 1,200 & 200 & 400 & 1,800 \\
ImplexConv & 1,028 & 200 & 400 & 1,628 \\
LongMemEval-S & 0 & 0 & 150 & 150 \\
\midrule
Total & 3,506 & 629 & 1,330 & 5,465 \\
\bottomrule
\end{tabular*}
\caption{Train/validation/test splits across benchmarks. LongMemEval-S is
zero-shot only.}
\label{tab:data-splits}
\end{table}

\subsubsection{Implementation details.}
We use BGE-M3 \citep{chen2024m3embedding} scores to form nested depth
prefixes within each benchmark's candidate set. LoCoMo and ImplexConv use
scene-disjoint splits. For HotpotQA, we score controlled top-50 pools
constructed from qrel gold documents and lexical candidates. We train at \(C_{20}\) with a \(C_5\) anchor and evaluate at
\(C_{20}\) and the unseen depth \(C_{50}\). LongMemEval-S is reserved
exclusively for zero-shot evaluation. We report means and sample standard deviations over three evaluation seeds.

\subsubsection{Baselines.} We evaluate seven generative listwise rerankers across 4B and 7B parameter
scales. For each backbone, \emph{Base} denotes the published checkpoint
evaluated under our unified pipeline, while \emph{AGLET} denotes the same
checkpoint tuned with our objective. The 4B group includes
MemSifter-4B-Thinking \citep{tan2025memsifter}, a Qwen3-4B-based
memory-retrieval model trained to rank conversational sessions;
Qwen3-4B-Thinking \citep{qwen32025}, which produces explicit reasoning traces;
and Qwen3-4B-Instruct \citep{qwen32025}, its instruction-tuned counterpart
without explicit reasoning. The 7B group includes Qwen2.5-7B-Instruct
\citep{qwen2.5}, a general-purpose instruction-tuned model; Rank-R1-7B
\citep{zhuang2025rankr1}, which applies GRPO to reasoning-based setwise
reranking; REARank-7B \citep{zhang2025rearank}, an RL-trained reasoning
reranker; and ReasonRank-7B \citep{liu2025reasonrank}, which combines
two-stage SFT and GRPO using synthesized reasoning-intensive ranking data.

\begin{table}[t]
\centering
{\small
\setlength{\tabcolsep}{1.32pt}
\renewcommand{\arraystretch}{1.1}
\begin{tabular}{lllll}
\toprule
\textbf{Backbone} & \textbf{LC} & \textbf{HP} & \textbf{IC} & \textbf{Avg. ($\Delta$)} \\
\midrule
\multicolumn{5}{c}{\textbf{Candidate Depth of 20}} \\
\midrule
\rowcolor{gray!15} Rank-R1-7B
& $52.53_{0.39}$ & $77.10_{0.55}$ & $9.92_{0.71}$
& $46.52_{0.27}$ \\ \rowcolor{gray!15}
\quad +AGLET
& $58.85_{0.65}$
& $86.68_{0.38}$
& $10.47_{0.57}$
& $52.00_{0.27}$ (\gain{5.49}) \\
REARank-7B
& $51.23_{0.50}$ & $78.95_{0.36}$ & $9.19_{0.83}$
& $46.46_{0.36}$ \\
\quad +AGLET
& $56.44_{0.85}$
& $82.59_{0.58}$
& $9.04_{0.14}$
& $49.36_{0.42}$ (\gain{2.90}) \\ \rowcolor{gray!15}
ReasonRank-7B
& $50.56_{1.34}$ & $72.91_{0.48}$ & $11.30_{0.81}$
& $44.92_{0.44}$ \\ \rowcolor{gray!15}
\quad +AGLET
& $57.27_{0.06}$
& $84.80_{0.16}$
& $11.91_{0.32}$
& $51.33_{0.11}$ (\gain{6.40}) \\
Q2.5-7B-I
& $52.76_{0.81}$ & $79.23_{0.23}$ & $10.24_{0.50}$
& $47.41_{0.34}$ \\
\quad +AGLET
& $56.82_{0.21}$
& $86.60_{0.38}$
& $10.27_{0.22}$
& $51.23_{0.12}$ (\gain{3.82}) \\ \rowcolor{gray!15}
Q3-4B-I
& $48.30_{0.76}$ & $78.42_{0.06}$ & $13.30_{0.16}$
& $46.67_{0.28}$ \\ \rowcolor{gray!15}
\quad +AGLET
& $55.63_{0.29}$
& $84.01_{0.23}$
& $16.39_{0.43}$
& $52.01_{0.22}$ (\gain{5.34}) \\
Q3-4B-Th
& $51.78_{0.94}$ & $81.51_{0.27}$ & $12.61_{0.41}$
& $48.63_{0.42}$ \\
\quad +AGLET
& $62.92_{0.37}$
& $85.13_{0.63}$
& $14.84_{0.28}$
& $54.30_{0.38}$ (\gain{5.66}) \\ \rowcolor{gray!15}
MemSifter-4B
& $60.69_{1.02}$ & $85.86_{0.28}$ & $14.96_{0.36}$
& $53.84_{0.13}$ \\ \rowcolor{gray!15}
\quad +AGLET
& $64.66_{0.02}$
& $90.68_{0.08}$
& $19.81_{0.21}$
& $58.38_{0.08}$ (\gain{4.55}) \\
\midrule
\multicolumn{5}{c}{\textbf{Candidate Depth of 50}} \\
\midrule
\rowcolor{gray!15} Rank-R1-7B
& $52.77_{0.82}$ & $75.17_{0.39}$ & $6.63_{0.62}$
& $44.86_{0.57}$ \\ \rowcolor{gray!15}
\quad +AGLET
& $59.80_{0.44}$
& $85.90_{0.26}$
& $8.48_{0.65}$
& $51.39_{0.29}$ (\gain{6.53}) \\
REARank-7B
& $48.91_{0.95}$ & $77.91_{0.06}$ & $5.78_{0.87}$
& $44.20_{0.44}$ \\
\quad +AGLET
& $55.46_{1.38}$
& $82.56_{0.28}$
& $6.99_{0.53}$
& $48.34_{0.37}$ (\gain{4.13}) \\ \rowcolor{gray!15}
ReasonRank-7B
& $44.38_{0.76}$ & $68.37_{0.52}$ & $7.02_{0.98}$
& $39.92_{0.49}$ \\ \rowcolor{gray!15}
\quad +AGLET
& $55.23_{1.02}$
& $84.46_{0.34}$
& $8.86_{0.76}$
& $49.52_{0.69}$ (\gain{9.59}) \\
Q2.5-7B-I
& $52.68_{0.58}$ & $75.09_{1.18}$ & $7.03_{0.65}$
& $44.93_{0.44}$ \\
\quad +AGLET
& $56.84_{0.54}$
& $85.18_{0.14}$
& $8.24_{0.97}$
& $50.09_{0.18}$ (\gain{5.15}) \\ \rowcolor{gray!15}
Q3-4B-I
& $44.43_{0.38}$ & $79.22_{0.42}$ & $12.72_{0.21}$
& $45.46_{0.28}$ \\ \rowcolor{gray!15}
\quad +AGLET
& $53.81_{0.44}$
& $85.63_{0.26}$
& $15.82_{0.62}$
& $51.75_{0.39}$ (\gain{6.30}) \\
Q3-4B-T
& $50.62_{1.01}$ & $82.86_{0.70}$ & $10.00_{0.17}$
& $47.83_{0.10}$ \\
\quad +AGLET
& $64.07_{0.60}$
& $85.27_{0.56}$
& $15.46_{0.60}$
& $54.93_{0.08}$ (\gain{7.11}) \\ \rowcolor{gray!15}
MemSifter-4B
& $60.50_{0.20}$ & $88.81_{0.29}$ & $15.88_{0.40}$
& $55.06_{0.15}$ \\ \rowcolor{gray!15}
\quad +AGLET
& $64.85_{0.17}$
& $93.69_{0.07}$
& $23.08_{0.29}$
& $60.54_{0.07}$ (\gain{5.47}) \\
\bottomrule
\end{tabular}}
\caption{Mean nDCG@5 on LoCoMo (LC), HotpotQA (HP), and ImplexConv (IC)
for each backbone and its AGLET-tuned variant. Subscripts give standard
deviations.}
\label{tab:main-plugin-results}
\end{table}

\subsection{Main Results}

Table~\ref{tab:main-plugin-results} reports nDCG@5 for each backbone before and after
AGLET tuning at $C_{20}$ and $C_{50}$. All seven backbones improve in macro-average nDCG@5 at both depths.
At $C_{20}$, ReasonRank-7B gains the most (+6.40) and REARank-7B the least (+2.90).
MemSifter-4B, already the strongest untuned backbone, gains 4.55-5.47 points,
showing the objective complements existing ranking specialization.

\begin{figure}[t]
\centering
        \includegraphics[width=\linewidth]{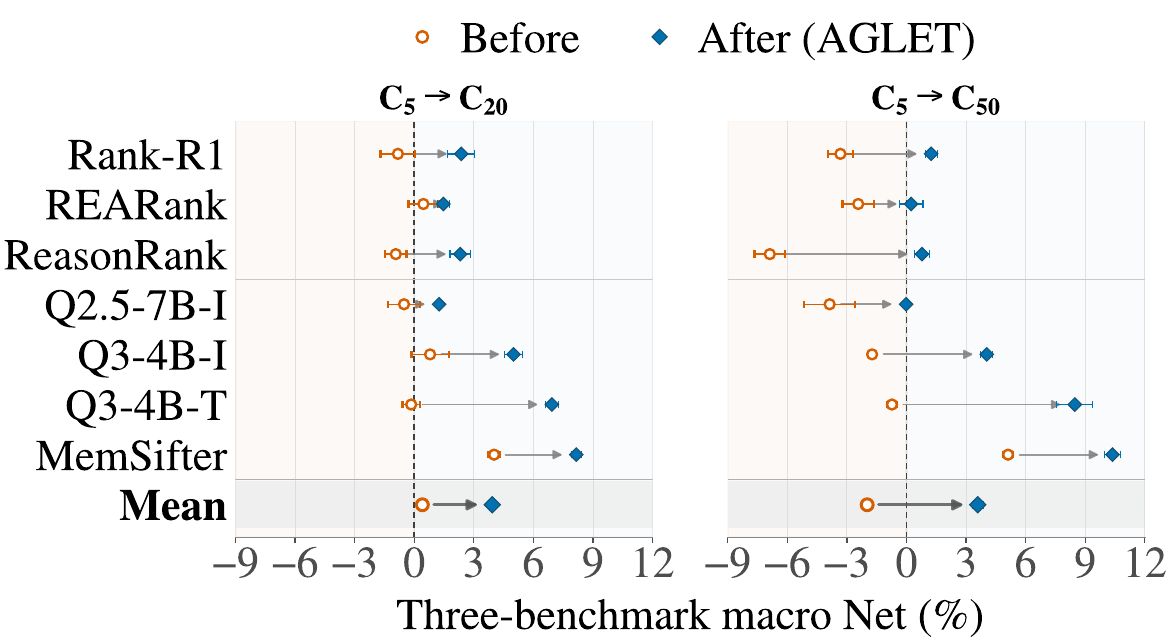}%
    \caption{Per-backbone Net for $C_5\!\rightarrow\!C_{20}$ and $C_5\!\rightarrow\!C_{50}$ before and after AGLET tuning.}
    \label{fig:per-model-net-shifts}
\end{figure}

The nDCG@5 gain over Base is larger at \(C_{50}\) than at \(C_{20}\) for every
backbone (e.g., +9.59 versus +6.40 for ReasonRank-7B).
Figure~\ref{fig:per-model-net-shifts} shows that AGLET improves mean Net
across the three benchmarks for all seven backbones at both depths.
At \(C_{50}\), MemSifter-4B increases Gain by 5.88~pp and Harm by 0.62~pp,
while ReasonRank-7B's improvement comes mainly from a 7.20-pp reduction in Harm.

The per-benchmark results expose one boundary. ImplexConv remains the lowest
absolute-nDCG benchmark, and REARank-7B on ImplexConv at $C_{20}$ shows the only
slightly negative mean change. This localized exception does not alter the 
macro-average trend, but it cautions us that there is still room for improvement 
in the gains across benchmarks.

\begin{figure}[t]
    \centering
    \includegraphics[width=\columnwidth]{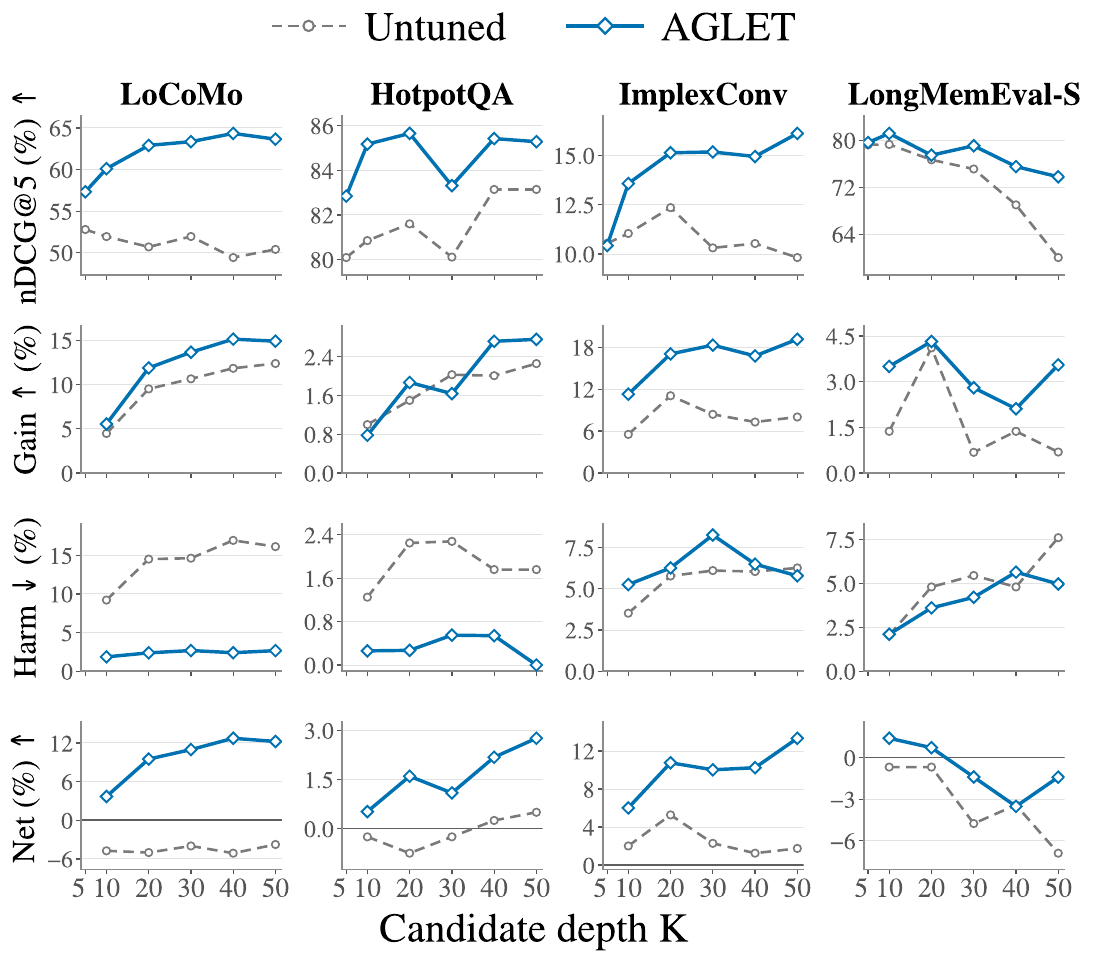}
    \caption{Depth-wise nDCG@5 and Gain--Harm results for Qwen3-4B-Thinking
    on three in-domain benchmarks and zero-shot LongMemEval-S, evaluated
    from \(C_5\) to \(C_{50}\).}
    \label{fig:depth-generalization}
\end{figure}

\subsubsection{Generalization across candidate depths.} 
Figure~\ref{fig:depth-generalization} presents performance against various candidate depths for
Qwen3-4B-Thinking from \(C_5\) to \(C_{50}\). Before tuning, increasing
candidate depth often causes nDCG@5 to decline or fluctuate as growing Harm
offsets the available Gain. After tuning, Qwen3-4B-Thinking outperforms its untuned counterpart at every
evaluated expanded depth. Its absolute nDCG@5 varies with depth, and Net stays
positive at all expanded depths on the three in-domain benchmarks. The advantage
at \(C_{50}\) demonstrates transfer beyond the expanded training depth. The
change in this advantage from \(C_{20}\) to \(C_{50}\) varies by benchmark.
On LoCoMo, lower Harm accounts for most of the Net improvement.

\begin{table}[ht]
\centering
\footnotesize
\setlength{\tabcolsep}{3pt}
\begin{tabular*}{\columnwidth}{@{\extracolsep{\fill}}lccc@{}}
\toprule
\textbf{Model} & \textbf{\(\Delta\)Gain} & \textbf{\(\Delta\)Harm}
& \textbf{\(\Delta\)Net} \\
\midrule
\multicolumn{4}{c}{\textit{7B Models (\(C_5\rightarrow C_{10}\))}} \\
\midrule
Qwen2.5-7B-Instruct & \(+0.50_{0.82}\) & \harmreduction{\(3.84_{0.41}\)} & \(+4.34_{1.02}\) \\
Rank-R1-7B          & \(+0.06_{1.07}\) & \harmreduction{\(4.06_{0.26}\)} & \(+4.12_{0.92}\) \\
REARank-7B          & \(-0.48_{0.38}\) & \harmreduction{\(0.50_{0.66}\)} & \(+0.02_{0.66}\) \\
ReasonRank-7B       & \(-0.34_{0.04}\) & \harmreduction{\(6.78_{1.79}\)} & \(+6.44_{1.77}\) \\
\midrule
\textit{7B avg}     & \(-0.07\) & \harmreduction{3.79} & \(+3.73\) \\
\midrule
\multicolumn{4}{c}{\textit{4B Models (\(C_5\rightarrow C_{50}\))}} \\
\midrule
MemSifter-4B        & \(+3.08_{2.15}\) & \(+0.68_{0.00}\)  & \(+2.39_{2.16}\) \\
Qwen3-4B-Instruct   & \(+2.38_{1.46}\) & \harmreduction{\(7.15_{0.66}\)} & \(+9.52_{1.44}\) \\
Qwen3-4B-Thinking   & \(+1.02_{1.72}\) & \harmreduction{\(3.57_{1.87}\)} & \(+4.59_{1.29}\) \\
\midrule
\textit{4B avg}     & \(+2.16\) & \harmreduction{3.34} & \(+5.50\) \\
\bottomrule
\end{tabular*}
\caption{Zero-shot expansion generalization on LongMemEval-S through
Gain--Harm decomposition. Subscripts denote standard
deviations across seeds.}
\label{tab:zero-shot-gh}
\end{table}

\subsubsection{Zero-Shot Generalization on LongMemEval-S}
LongMemEval-S is excluded from training, hyperparameter tuning, and checkpoint
selection, providing an unseen benchmark for evaluating expansion transfer.
Table~\ref{tab:zero-shot-gh} reports changes in Gain, Harm, and Net for all
seven backbones. We evaluate the 7B models from \(C_5\) to \(C_{10}\), the
largest depth feasible within their 128K context window, and the 4B models
from \(C_5\) to \(C_{50}\). AGLET improves average Net by \(3.73\) pp and
\(5.50\) pp for the 7B and 4B groups, respectively.

The two groups exhibit different improvement mechanisms. For the 7B models,
the gain is almost entirely Harm-driven: average Harm decreases by \(3.79\)
pp, while Gain remains nearly unchanged (\(-0.07\) pp). For the 4B models,
both increased Gain (\(+2.16\) pp) and reduced Harm (\(-3.34\) pp)
contribute. The largest Harm reductions occur for ReasonRank-7B
(\(6.78\) pp) and Qwen3-4B-Instruct (\(7.15\) pp). MemSifter-4B instead
improves primarily through Gain, whose \(3.08\)-pp increase outweighs a
\(0.68\)-pp rise in Harm. REARank-7B shows near-zero Net change, indicating
limited additional headroom in this setting. Overall, AGLET transfers to an
unseen benchmark through both evidence recovery and reduced displacement,
with their relative contributions varying across backbones.

\begin{table}[ht]
\centering
\setlength{\tabcolsep}{4pt}
{\footnotesize
\begin{tabular}{@{}lccc@{}}
\toprule
\textbf{Method} & \textbf{LoCoMo} & \textbf{HotpotQA} & \textbf{ImplexConv} \\
\midrule
AGLET & $\mathbf{64.7_{0.0}}$ & $\mathbf{90.7_{0.1}}$ & $\mathbf{19.8_{0.2}}$ \\
\quad w/o Pairwise
& $61.9_{0.6}$ (\loss{2.8}) & $86.9_{0.5}$ (\loss{3.8}) & $16.9_{0.1}$ (\loss{2.9}) \\
\quad w/o \(\Delta\)nDCG
& $60.0_{0.2}$ (\loss{4.7}) & $86.7_{0.2}$ (\loss{4.0}) & $15.8_{0.2}$ (\loss{4.0}) \\
\quad w/o GRPO
& $56.8_{0.9}$ (\loss{7.9}) & $85.5_{0.2}$ (\loss{5.2}) & $11.8_{0.0}$ (\loss{8.0}) \\
\bottomrule
\end{tabular}}
\caption{$C_{20}$ nDCG@5 ablation study.}
\label{tab:ablation}
\end{table}

\subsection{Ablation Study}
Table~\ref{tab:ablation} isolates three design choices on MemSifter-4B at
$C_{20}$: pairwise anchoring, dense $\Delta$nDCG feedback, and reward-based
GRPO optimization.

\noindent\textbf{(1) w/o Pairwise:} We remove all shallow-anchor-relative
terms, i.e., $\Delta$nDCG, Gain, Harm, and the protected-evidence loss, and train
with absolute expanded-list nDCG@5 under GRPO. The $2.78$-$3.76$ point drop
shows that anchor-relative optimization adds value beyond directly optimizing
absolute ranking quality.

\noindent\textbf{(2) w/o $\Delta$nDCG:} We retain the pairwise structure but
set \(\alpha_{+}=\alpha_{-}=0\), preserving binary Gain-Harm and the
protected-evidence loss. The $3.96$-$4.66$ point degradation shows that sparse
state transitions do not replace dense feedback on top-5 rank quality.

\noindent\textbf{(3) w/o GRPO:} We replace GRPO with standard SFT, producing the largest drop ($5.21$-$7.97$ points). This
supports reward-based optimization over behavior cloning, although the result
compares the overall training paradigms rather than isolating group-relative
advantage alone.

\begin{figure}[t]
    \centering
    \includegraphics[width=\columnwidth]{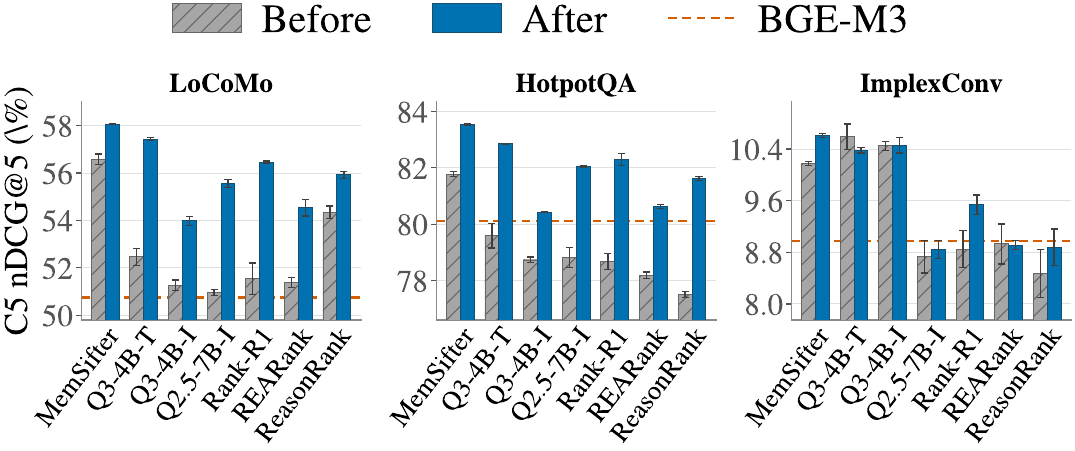}
    \caption{Shallow-depth stability before and after AGLET tuning across
    seven backbones and three benchmarks. Dashed lines denote the BGE-M3 first-stage baseline.}
    \label{fig:c5-stability}
\end{figure}

\subsection{Does expansion-aware tuning preserve shallow-depth quality?}
Optimizing a reranker for deeper candidate pools could de-
grade its shallow-pool behavior, allowing expanded-depth
gains to come at the expense of evidence already recovered
at C5. The protected-evidence loss is designed to prevent
this failure by penalizing losing gold items placed in shal-
low pool. Fig.~\ref{fig:c5-stability} 
shows that AGLET preserves or improves C5
nDCG@5 in 20 of the 21 backbone and benchmark combina-
tions. The sole exception is Qwen3-4B-Thinking on Implex-
Conv, where the decrease is only 0.21 pp and is comparable
to seed-level variation. At the macro level, C5 nDCG@5 in-
creases from 52.65 to 55.99 on LoCoMo, from 79.04 to 81.92
on HotpotQA, and from 9.46 to 9.66 on ImplexConv. These
results show that AGLET’s expanded-depth improvements
do not generally rely on sacrificing shallow-pool ranking
quality, supporting our anchor-guided objective.

\section{Conclusion}
Candidate expansion can recover new evidence but also displace evidence
already found, a trade-off we term \emph{lost in the expansion}. AGLET
addresses this failure through anchor-guided tuning that balances Gain and
Harm while preserving the standard reranking interface. Across seven
backbones, multiple benchmarks, and candidate depths, AGLET consistently
improves expansion robustness, although residual query-level Harm remains an
important direction for future work.

\section*{Acknowledgments}
This work was supported by the National Natural Science Foundation of China
(Grant No. 62476053), NSFC Key International (Regional) Joint Research Program
(Grant No. W2511067), the Green Buildings Innovation Cluster 2.0 Challenge Call
for Decarbonisation (GBIC R\&D/2025/4), and the Fundamental Research Funds for
the Central Universities (Grant No. ZYGX2024J003).

\bibliography{references}

\clearpage
\appendix
\setcounter{secnumdepth}{1}

\section{Benchmark Processing}

Candidates are constructed as nested pools of varying depths, with BGE-M3 used to compute cosine similarity between each
query and its candidates. BGE-M3 is used only for within-pool scoring, not for full-corpus retrieval.

\noindent\textbf{LoCoMo.} We merge four test tasks from the MTEB LoCoMo
benchmark---multi-hop, single-hop, temporal
reasoning, and adversarial---into a single benchmark, preserving the source
task identity. Candidate sessions
are taken directly from the MTEB-provided top-ranked lists and re-scored
with BGE-M3. Data are split by scene (scenes 0--6 for training, scene~7 for
validation, scenes 8--9 for testing), preventing information leakage across
splits within the same long-term dialogue.

\noindent\textbf{HotpotQA.} From the 7,405 BEIR HotpotQA test queries, we randomly sample 1,800 queries.
Candidates are constructed via lexical overlap with the full 5.2M corpus. The 1,800 queries are split into
1,200 training, 200 validation, and 400 test queries.

\noindent\textbf{ImplexConv.} We use the ImplexConv-supportive benchmark, containing 814 multi-session personalized
conversation scenarios with approximately 107 sessions each. Empty sessions are filtered out,
yielding 63--107 sessions per scenario. Data are split by scenario (scenes
0--513 for training, 514--613 for validation, 614--813 for testing), and two 
QA pairs are randomly sampled per scenario.

\noindent\textbf{LongMemEval-S.} From the cleaned LongMemEval-S benchmark, we filter for samples with 50--59 candidate
sessions and randomly select 150 queries. Each session is
converted to a unified text format, and BGE-M3 similarity is computed
against all haystack sessions. All 150 queries are reserved exclusively for
zero-shot evaluation; none participate in training, hyperparameter tuning,
or checkpoint selection.

\section{Training Configuration}

Training uses the reward defined under \emph{Pair-Delta-Harm Objective} in the main paper.
We set \(\alpha_{+}=5.0>\alpha_{-}=2.0\) to encourage exploration of newly
exposed evidence while still penalizing degradation.
\(\beta=3.0>\lambda=2.0\) reflects our design choice to reward gain more
aggressively than harm is penalized at the binary level, since the dense
\(r_\Delta\) already captures rank-sensitive degradation;
\(\mu=2.0\) weights the protected-evidence retention penalty.
The invalid reward of \(-15\) is set well below the minimum achievable
valid reward to create a clear separation from ranking errors.

Optimization is performed via LoRA-GRPO using the veRL framework with vLLM
inference. We set LoRA rank to~8 and alpha to~16, following the standard
configuration for Qwen-family 4B-scale models in the veRL framework; a
larger rank of~32 was tested in early experiments but did not yield
improvements and increased memory pressure.
The learning rate of \(5\times10^{-6}\) is within the standard range for
LoRA fine-tuning (roughly one order of magnitude below full-parameter
fine-tuning rates); an initial value of \(1\times10^{-5}\) produced
increasing gradient norms during training and was reduced after diagnosis.
The KL coefficient of~0.02 follows the GRPO default and was diagnostically
corrected from an initial setting of~0 (disabled KL), which caused
unbounded policy drift away from the frozen base model and increased
evidence displacement.
We use 4~rollouts per prompt and a batch size of~8, constrained by the
memory capacity of 4~NVIDIA RTX~5090 32GB GPUs. 
The maximum response length of 128~tokens accommodates the compact JSON
ranking format with ample headroom.
Training runs for one epoch (438~steps); early experiments extending to
three epochs showed no validation improvement and encountered CUDA
out-of-memory issues at longer sequence lengths. 

All benchmarks use BGE-M3 as the
first-stage retriever, with candidates constructed as nested pools of
varying depths.  Where sample standard deviations are reported, experiments are repeated across
three random seeds (0, 5, and 42); values are macro-averages with
sample standard deviations (ddof=1) across these runs.
In an exploratory analysis of evaluation seed~0, we compared per-query
full-set nDCG@5 using two-sided paired Wilcoxon signed-rank tests.
We applied Benjamini--Hochberg correction across the 62
backbone--benchmark--depth comparisons with complete query coverage.
At a false discovery rate of \(0.05\), 49 comparisons were significant.
AGLET had higher mean nDCG@5 in all 49.

\section{Per-Model Expansion Patterns}

\begin{figure*}[t]
    \centering
    \includegraphics[width=\textwidth]{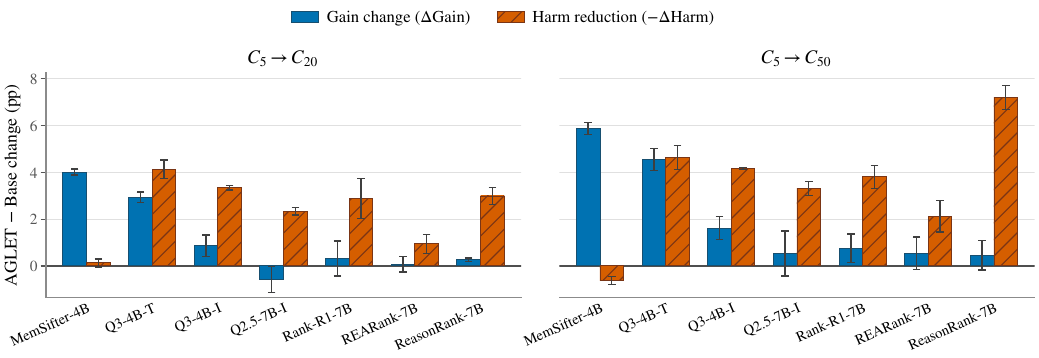}
    \caption{Per-model changes in candidate-expansion Gain and Harm after
    AGLET relative to each base reranker. Values are equal-weight
    macro-averages over LoCoMo, HotpotQA, and ImplexConv. Bars show means over
    evaluation runs, and error bars denote sample standard
    deviations. Harm reduction is defined as \(-\Delta\)Harm, so positive values
    indicate reduced Harm and negative values indicate increased Harm. Within
    each model condition (Base or AGLET), Gain and Harm are computed only on
    paired rows whose \(C_5\) and expanded-depth ranking outputs both pass strict
    output validation.}
    \label{fig:per-model-gain-harm}
\end{figure*}

Figure~\ref{fig:per-model-gain-harm} breaks down the per-backbone Net shifts
shown in Figure~\ref{fig:per-model-net-shifts} of the main paper into changes in Gain and Harm. We plot
the change in Gain directly and reverse the sign of the Harm change, so
positive bars consistently denote improvement. The resulting patterns separate two contribution profiles
that are hidden by the seven-model average. MemSifter-4B is primarily
Gain-driven: at \(C_{20}\), its mean Gain increase is 4.01 percentage points
(pp), while its mean Harm reduction is only 0.13 pp. In contrast, the changes
for Qwen3-4B-Instruct, Rank-R1-7B, and ReasonRank-7B are dominated by reduced
evidence displacement. Qwen2.5-7B-Instruct provides the clearest \(C_{20}\)
example: its mean Gain change is slightly negative (\(-0.58\) pp), but a
2.34-pp mean Harm reduction still improves its Net effect.

The contrast in relative contributions grows at \(C_{50}\). ReasonRank-7B has a
mean Harm reduction of 7.20 pp with a mean Gain increase of 0.46 pp, whereas
MemSifter-4B gains 5.88 pp of newly recovered evidence but increases Harm by
0.62 pp. Thus, the positive macro-average Net changes do not arise from one
uniform pattern: AGLET changes both new-evidence recovery and evidence
retention, but their relative contributions depend on the backbone.

\section{Comparison with First-Stage Retrieval}

Table~\ref{tab:bge-m3-c20} compares first-stage BGE-M3 retrieval with
reranking at \(C_{20}\). It shows all seven untuned backbones and the
AGLET-tuned counterpart of every backbone that falls below BGE-M3 on at
least one benchmark.

\begin{table}[ht]
\centering
\small
\setlength{\tabcolsep}{4pt}
\begin{tabular*}{\columnwidth}{@{\extracolsep{\fill}}lrrr@{}}
\toprule
\textbf{Model} & \textbf{HotpotQA} & \textbf{LoCoMo} & \textbf{ImplexConv} \\
\midrule
BGE-M3 (retrieval) & 80.10 & 50.75 & 8.98 \\
\midrule
\multicolumn{4}{@{}l@{}}{\textit{Untuned rerankers}} \\
Qwen2.5-7B-Instruct  & \underline{79.23} & 52.76 & 10.24 \\
Rank-R1-7B           & \underline{77.10} & 52.53 & 9.92 \\
REARank-7B           & \underline{78.95} & 51.23 & 9.19 \\
ReasonRank-7B        & \underline{72.91} & \underline{50.56} & 11.30 \\
Qwen3-4B-Instruct    & \underline{78.42} & \underline{48.30} & 13.30 \\
Qwen3-4B-Thinking    & 81.51 & 51.78 & 12.61 \\
MemSifter-4B-Thinking & 85.86 & 60.69 & 14.96 \\
\midrule
\multicolumn{4}{@{}l@{}}{\textit{AGLET-tuned rerankers}} \\
Qwen2.5-7B-Instruct  & \textbf{86.60} & 56.82 & 10.27 \\
Rank-R1-7B           & \textbf{86.68} & 58.85 & 10.47 \\
REARank-7B           & \textbf{82.59} & 56.44 & 9.04 \\
ReasonRank-7B        & \textbf{84.80} & \textbf{57.27} & 11.91 \\
Qwen3-4B-Instruct    & \textbf{84.01} & \textbf{55.63} & 16.39 \\
\bottomrule
\end{tabular*}
\caption{\(C_{20}\) nDCG@5 for BGE-M3 alongside the three-seed reranker
means from Table~\ref{tab:main-plugin-results}.
Underlining marks scores below BGE-M3, and bold marks the corresponding
scores that exceed BGE-M3 after AGLET tuning.}
\label{tab:bge-m3-c20}
\end{table}

At \(C_{20}\), five of seven untuned rerankers score below BGE-M3 on
HotpotQA, and two do so on LoCoMo. All seven untuned rerankers already
exceed BGE-M3 on ImplexConv. Each of the seven backbone--benchmark
combinations with a deficit exceeds the BGE-M3 score after AGLET tuning.
For example, ReasonRank-7B improves from 50.56 to 57.27 on LoCoMo, where
BGE-M3 scores 50.75.

\section{Zero-Shot Generalization on LongMemEval-S}

\begin{figure*}[t]
    \centering
    \includegraphics[width=\textwidth]{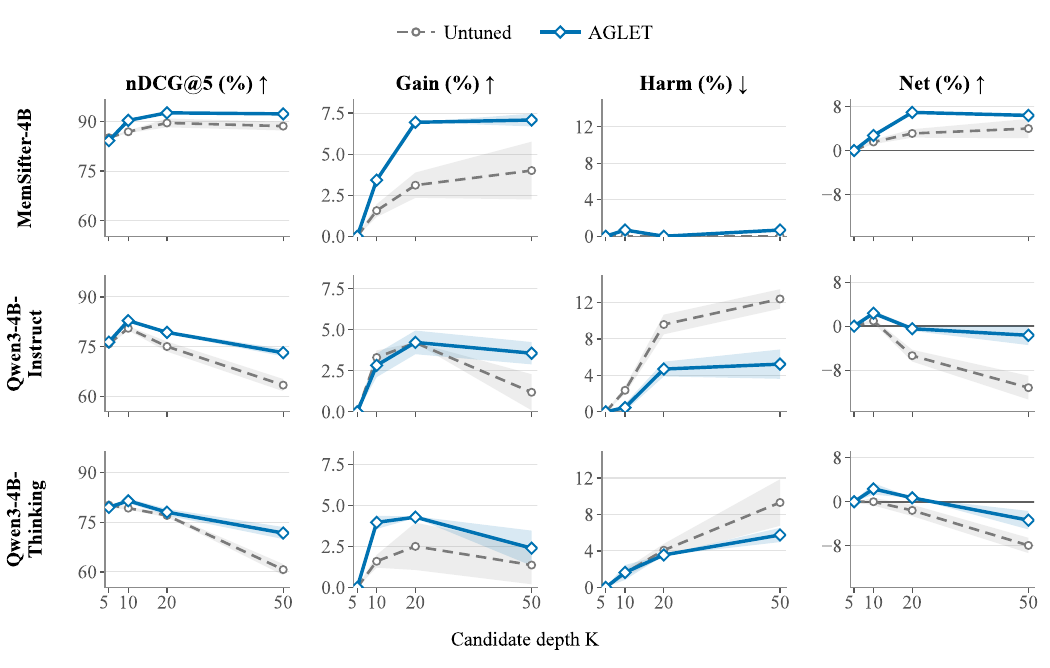}
    \caption{Zero-shot ranking and expansion outcomes for three 4B backbones
    on LongMemEval-S at four candidate depths.
    Gray dashed lines and blue solid lines show untuned and AGLET means over
    three evaluation seeds, respectively, with bands indicating \(\pm 1\)
    sample standard deviation.}
    \label{fig:zero-shot-depth}
\end{figure*}

\subsection{nDCG@5 Gains Across Depths}

Table~\ref{tab:zero-shot-ndcg} reports \(\Delta\)nDCG@5 across all evaluated
depths for all seven backbones. Empty cells indicate depth--model
combinations that were not evaluated due to context-length constraints
(7B models at \(C_{20}\)/\(C_{50}\)).

\begin{table}[ht]
\centering
\footnotesize
\setlength{\tabcolsep}{2pt}
\begin{tabular}{@{}lcccc@{}}
\toprule
\textbf{Model} & \textbf{\(C_5\)} & \textbf{\(C_{10}\)}
& \textbf{\(C_{20}\)} & \textbf{\(C_{50}\)} \\
\midrule
\multicolumn{5}{c}{\textit{7B Models}} \\
\midrule
Qwen2.5-7B-Inst & \(+1.28_{0.52}\) & \(+5.63_{1.81}\) & --- & --- \\
Rank-R1-7B      & \(+2.93_{1.22}\) & \(+5.45_{0.47}\) & --- & --- \\
REARank-7B      & \(+3.01_{2.08}\) & \(+3.06_{1.21}\) & --- & --- \\
ReasonRank-7B   & \(+5.98_{2.14}\) & \(+10.60_{1.59}\) & --- & --- \\
\midrule
\textit{7B avg} & \(+3.30\) & \(+6.19\) & --- & --- \\
\midrule
\multicolumn{5}{c}{\textit{4B Models}} \\
\midrule
MemSifter-4B    & \(-0.91_{0.14}\) & \(+3.43_{0.34}\) & \(+3.05_{1.41}\)  & \(+3.69_{1.44}\) \\
Qwen3-4B-Inst   & \(+0.54_{0.72}\) & \(+2.30_{1.11}\) & \(+4.27_{1.44}\)  & \(+9.79_{2.53}\) \\
Qwen3-4B-Think  & \(-0.68_{0.59}\) & \(+2.22_{0.34}\) & \(+0.99_{0.54}\)  & \(+11.03_{3.04}\) \\
\midrule
\textit{4B avg} & \(-0.35\) & \(+2.65\) & \(+2.77\) & \(+8.17\) \\
\bottomrule
\end{tabular}
\caption{Zero-shot \(\Delta\)nDCG@5 on LongMemEval-S across depths.
\(\Delta = \text{AGLET} - \text{Base}\).}
\label{tab:zero-shot-ndcg}
\end{table}

Three patterns stand out. First, AGLET improves nDCG@5 on this unseen
benchmark for almost every model--depth combination with non-trivial Base
performance, consistent with the in-domain results. Second, gains grow with
depth: the 4B macro-average increases from \(+2.65\) pp at \(C_{10}\) through
\(+2.77\) pp at \(C_{20}\) to \(+8.17\) pp at \(C_{50}\), and the 7B \(C_{10}\) gain
(\(+6.19\) pp) already exceeds the 7B \(C_{20}\) in-domain gain. Third, \(C_{5}\)
performance is stable or improved (7B: \(+1.28\) to \(+5.98\) pp; 4B: within
\(\pm 1\) pp), confirming that expansion-aware training does not degrade
shallow-pool quality. ReasonRank-7B and Qwen3-4B-Thinking show the largest
gains---both suffered severe Base collapse at deeper pools on this benchmark.

\subsection{Depth-Wise Curve Analysis}

Figure~\ref{fig:zero-shot-depth} reports nDCG@5 and the Gain--Harm
decomposition at \(C_5\), \(C_{10}\), \(C_{20}\), and \(C_{50}\).
Both AGLET-tuned Qwen3-4B variants peak at \(C_{10}\) in nDCG@5 and
outperform their untuned counterparts at each evaluated expanded depth.
At \(C_{50}\), nDCG@5 improves by 9.79~pp for Instruct and 11.03~pp for
Thinking. Harm falls from \(12.38\%\) to \(5.23\%\) for Instruct and from
\(9.31\%\) to \(5.75\%\) for Thinking. Net remains negative for both at
\(C_{50}\) (\(-1.67\) and \(-3.36\)~pp, respectively).

Untuned MemSifter-4B already has positive Net at each evaluated expanded
depth. At \(C_{50}\), AGLET raises its Gain from \(4.00\%\) to \(7.08\%\)
while its Harm stays below \(1\%\).

\begin{table*}[t]
\centering
\small
\setlength{\tabcolsep}{5pt}
\begin{tabular*}{\textwidth}{@{\extracolsep{\fill}}lcccccc@{}}
\toprule
& \multicolumn{3}{c}{\textbf{\(C_5\) Success \(\Delta\)}}
& \multicolumn{3}{c}{\textbf{\(C_5\rightarrow C_{20}\) Pair \(\Delta\)}} \\
\cmidrule(lr){2-4} \cmidrule(lr){5-7}
\textbf{Model} & \textbf{LoCoMo} & \textbf{HotpotQA} & \textbf{ImplexConv}
& \textbf{LoCoMo} & \textbf{HotpotQA} & \textbf{ImplexConv} \\
\midrule
MemSifter-4B        & \(0.00_{0.00}\) & \(0.00_{0.00}\) & \(0.00_{0.00}\)
& \(0.00_{0.00}\) & \(-0.17_{0.14}\) & \(0.00_{0.25}\) \\[2pt]
Qwen3-4B-Thinking   & \(0.00_{0.00}\) & \(-0.67_{0.14}\) & \(-0.08_{0.14}\)
& \(-0.18_{0.30}\) & \loss{\(6.83_{0.38}\)} & \(+0.25_{0.25}\) \\[2pt]
Qwen3-4B-Instruct   & \(0.00_{0.00}\) & \(0.00_{0.00}\) & \(-0.42_{0.14}\)
& \(+0.61_{0.15}\) & \(+0.67_{0.14}\) & \(0.00_{0.00}\) \\[2pt]
Qwen2.5-7B-Instruct & \gain{\(2.11_{0.70}\)} & \(+0.42_{0.14}\) & \(+0.83_{1.70}\)
& \gain{\(2.28_{1.10}\)} & \(+0.33_{0.29}\) & \gain{\(2.08_{2.18}\)} \\[2pt]
Rank-R1-7B          & \gain{\(2.54_{0.40}\)} & \(+0.75_{0.25}\) & \gain{\(6.67_{1.28}\)}
& \gain{\(3.86_{1.06}\)} & \gain{\(2.17_{0.52}\)} & \gain{\(9.33_{1.77}\)} \\[2pt]
REARank-7B          & \(+0.35_{0.15}\) & \(+0.33_{0.29}\) & \(+1.42_{0.14}\)
& \gain{\(3.16_{0.26}\)} & \(+0.17_{0.72}\) & \gain{\(2.25_{0.00}\)} \\[2pt]
ReasonRank-7B       & \(0.00_{0.00}\) & \(0.00_{0.00}\) & \(+0.50_{0.50}\)
& \(+0.18_{0.15}\) & \(+0.42_{0.58}\) & \(+0.75_{0.50}\) \\[2pt]
\midrule
\textit{Macro-avg}  & \(+0.71\) & \(+0.12\) & \(+1.27\)
& \(+1.42\) & \(+0.68\) & \(+2.09\) \\
\bottomrule
\end{tabular*}
\caption{Mean changes (\(\Delta = \text{AGLET} - \text{Base}\)) in
format success rates, in percentage points.
Subscripts give the sample standard deviation of the per-seed changes
across seeds 0, 5, and 42.}
\label{tab:format-validity}
\end{table*}

\section{Format Validity Across Depths}

A central requirement for any expansion-aware training method is that it
must not degrade the model's ability to produce syntactically valid
outputs.  We enforce strict output validation on every model response:
the output must be valid JSON, contain exactly the expected number of
ranked candidates, contain no duplicate local indices, and contain no
out-of-range indices.  An output that fails any of these checks is
classified as \textit{invalid}.

\subsection{Stability of $C_5$ and Pair Validity}

Table~\ref{tab:format-validity} reports the change in \(C_5\) Success and
\(C_5\rightarrow C_{20}\) Pair Success after AGLET tuning, computed as
macro-averages across evaluation runs.  \(C_5\) Success
is the proportion of queries whose \(C_5\) output passes strict validation;
\(C_5\rightarrow C_{20}\) Pair Success is the proportion of queries for which
\textit{both} the \(C_5\) and \(C_{20}\) outputs pass validation.  These
two metrics jointly characterize whether expansion-aware training
introduces format regressions at either the shallow anchor depth or the
expanded depth.

Three patterns emerge.  First, the macro-average \(\Delta\) is positive
across all benchmark--metric combinations: format validity is, on average,
\textit{improved} by AGLET tuning rather than degraded.  The improvement is
largest on ImplexConv (\(C_5\) Success \(+1.27\) pp; Pair \(+2.09\) pp), which is
also the most challenging benchmark for base model format compliance.
Second, the benefit is concentrated in backbones whose base format
validity is imperfect: Rank-R1-7B (\(+6.67\) pp \(C_5\) Success, \(+9.33\) pp
Pair on ImplexConv), REARank-7B (\(+3.16\) pp Pair on LoCoMo), and
Qwen2.5-7B-Instruct (\(+2.28\) pp Pair on LoCoMo) account for nearly all of
the positive aggregate signal.  Models that already achieve near-perfect
base validity---MemSifter-4B, ReasonRank-7B, and the Qwen3-4B variants on
LoCoMo---remain at ceiling, confirming that AGLET does not erode existing
format compliance. Third, the standard deviation across seeds is below
\(1\)~pp in 36 of the 42 entries with subscripts.

\subsection{Format Stability at Extended Depths}

Table~\ref{tab:format-c50} reports post-tuning \(C_5\rightarrow C_{50}\) Pair
Success rates. Base summaries lack \(C_{50}\) pair success for some seeds,
so the table reports absolute rates after AGLET tuning.

\begin{table}[t]
\centering
\small
\setlength{\tabcolsep}{4pt}
\begin{tabular*}{\columnwidth}{@{\extracolsep{\fill}}lccc@{}}
\toprule
\textbf{Model} & \textbf{LoCoMo} & \textbf{HotpotQA} & \textbf{ImplexConv} \\
\midrule
MemSifter-4B        & 100.00 & 99.33 & 99.58 \\
Qwen3-4B-Thinking   & 99.30  & \textbf{90.50} & 99.42 \\
Qwen3-4B-Instruct   & 99.39  & 99.83 & 99.08 \\
Qwen2.5-7B-Instruct & 97.72  & 99.33 & 88.75 \\
Rank-R1-7B          & 99.30  & 100.00 & 96.75 \\
REARank-7B          & 97.19  & 98.58 & 91.58 \\
ReasonRank-7B       & 99.39  & 99.58 & 94.92 \\
\midrule
\textit{Macro-avg}  & 98.90  & 98.16 & 95.72 \\
\bottomrule
\end{tabular*}
\caption{\(C_5\rightarrow C_{50}\) Pair Success after AGLET (\%). Values are
macro-averages across evaluation runs.}
\label{tab:format-c50}
\end{table}

At \(C_{50}\), the median across the 21 backbone--benchmark combinations
was \(99.30\%\), and 16 combinations exceeded \(97\%\).
The two lowest rates were \(88.75\%\) for Qwen2.5-7B-Instruct on ImplexConv
and \(90.50\%\) for Qwen3-4B-Thinking on HotpotQA.

\subsection{Implications for Reported Metrics}

We report full-set nDCG@5 over all queries with non-empty gold evidence.
An invalid output is treated as an empty ranking and therefore receives
zero nDCG. For the paired Gain, Harm, Preserved, Failed, and
\(\Delta\)nDCG statistics, we require valid outputs at both \(C_5\) and
\(C_K\) within each condition. We apply this filter separately to Base
and AGLET, so the query sets can differ. After AGLET tuning, Pair Success
averaged across backbones and benchmarks was \(98.37\%\) at \(C_{20}\) and
\(97.60\%\) at \(C_{50}\).

As a sensitivity check in evaluation seed~0, we recomputed Gain, Harm,
and Net on the same queries for both conditions, requiring all four
outputs to pass validation. At \(C_{20}\), the shared set covered
\(96.62\%\) of queries on average across all 21 backbone--benchmark
combinations. On this set, AGLET increased Gain by 1.12~pp, reduced Harm
by 2.61~pp, and improved Net by 3.73~pp. At \(C_{50}\), we had complete
outputs for 20 combinations, excluding Qwen2.5-7B-Instruct on
ImplexConv. Across these combinations, the shared set covered \(96.03\%\)
of queries on average. AGLET increased Gain by 1.61~pp, reduced Harm by
3.46~pp, and improved Net by 5.07~pp.

\end{document}